\documentclass{article}
\usepackage{spconf,amsmath,amssymb,amsfonts,graphicx,hyperref, bm}
\usepackage{booktabs}
\usepackage{microtype}

\title{High-Dimensional Marginal Behavior of Multivariate Laplace Distributions: Application to Independent Vector Analysis}
\name{Weixin Wang, Trung Vu, Erdem Kumbasar,  Anindya Roy, and Tülay Adali}
\address{University of Maryland, Baltimore County, Baltimore, MD 21250, USA}
\begin{document}
%
\maketitle
\begin{abstract}
Multivariate Laplace distributions (MLDs) are widely used in statistical signal processing for modeling dependent, non-Gaussian, and heavy-tailed observations. Among their different multivariate constructions, the Type-II MLD is particularly attractive due to its simple exponential-form density, which facilitates modeling and algorithm development. However, different constructions all referred to as MLDs can exhibit fundamentally different statistical properties, particularly in high dimensions. In this work, we compare two commonly used constructions, referred to as Type-I and Type-II MLDs, with emphasis on their dimension-dependent marginal behavior. We show that the Type-I MLD retains Laplacian marginals independently of dimension, whereas the Type-II marginals become increasingly Gaussian-like and approach Gaussianity as the dimension increases. We theoretically characterize this behavior and validate it through numerical simulations. We further demonstrate its practical implications using independent vector analysis (IVA), where the decreasing higher-order statistical (HOS) information of Type-II sources can affect source identification, while sufficient second-order statistical (SOS) diversity can support separation. These results highlight the importance of distinguishing between MLD constructions when modeling and processing high-dimensional non-Gaussian signals.
\end{abstract}
\section{Introduction}
\label{sec:intro}

Non-Gaussian statistical models play an important role in signal processing, particularly when observations exhibit sparse or heavy-tailed behavior that cannot be adequately represented by Gaussian distributions \cite{Hyvarinen2001ICA}. The Laplace distribution is a common model for such signals, and its extension to the multivariate setting provides a useful framework for jointly modeling heavy-tailed observations with statistical dependence \cite{Eltoft2006MLD}. Multivariate Laplace distributions (MLDs) have been considered in a variety of signal processing applications. For example, MLDs have been used to model discrete Fourier transform coefficients of speech signals \cite{Eltoft2006MLD}, for reconstruction of missing log-spectral features in noise-robust speech recognition \cite{Mohammadi2011MLD}, and as multivariate source models in joint blind source separation (JBSS) \cite{Kim2006IVA,bhinge2019spatial}. These applications illustrate the relevance of MLDs for representing dependent non-Gaussian signals in statistical signal processing.

Unlike the univariate Laplace distribution, there is no unique multivariate extension, and different constructions can exhibit distinct statistical properties. We consider two common forms, Type-I and Type-II MLDs \cite{Eltoft2006MLD,shi2022tweedie,kotz2001laplace}. The Type-II MLD, in particular, has been widely used in signal processing applications such as speech processing and blind source separation, owing in part due to its simple and analytically tractable structure. Although both constructions reduce to the univariate Laplace distribution for $K=1$, as we show in this paper, their high-dimensional behavior differs substantially. Type-I retains Laplacian marginals for all $K$, whereas the Type-II marginals become increasingly Gaussian as $K$ grows. Given the practical use of Type-II MLDs as non-Gaussian source models, this dimension-dependent behavior raises an important question: whether the assumed non-Gaussian characteristics are preserved as the multivariate dimension increases, and how their loss may affect algorithms that rely on source non-Gaussianity.

In this work, we compare the high-dimensional behavior of Type-I and Type-II MLDs. We show that Type-I retains Laplacian marginals for all \(K\), whereas standardized Type-II marginals approach Gaussianity as \(K\) increases. We further demonstrate the practical implications of this distinction for source-separation performance using independent vector analysis with a multivariate Laplace source model based on second-order statistics (IVA-L-SOS).
\section{HIGH-DIMENSIONAL BEHAVIOR OF MULTIVARIATE LAPLACE MODELS}
\subsection{Multivariate Laplace Distributions}

The univariate Laplace distribution admits multiple extensions to the
multivariate setting. We consider two such constructions, referred to as
Type-I and Type-II MLDs.

Let $\mathbf{y}\in\mathbb{R}^{K}$ denote a zero-mean
$K$-dimensional random vector. The probability density function (pdf)
of the Type-I MLD is given by~\cite{Eltoft2006MLD}: 
\vspace{-0.2cm}
\begin{equation}
\begin{aligned}
p_{\mathrm{I}}(\mathbf{y} \mid \boldsymbol{\Sigma})
&=
\frac{2}
{(2\pi)^{K/2}|\boldsymbol{\Sigma}|^{1/2}}
\left(
\frac{1}{2}
\mathbf{y}^{\top}
\boldsymbol{\Sigma}^{-1}
\mathbf{y}
\right)^{\frac{1}{2}-\frac{K}{4}}
\\
&\quad\times
K_{1-\frac{K}{2}}
\left(
\sqrt{
2\mathbf{y}^{\top}
\boldsymbol{\Sigma}^{-1}
\mathbf{y}
}
\right),
\end{aligned}
\label{eq:typeI_mld}
\end{equation}
where $K_{\nu}(\cdot)$ denotes the modified Bessel function of the
second kind and
$\boldsymbol{\Sigma}
=\mathbb{E}[\mathbf{y}\mathbf{y}^{\top}]
\succ\mathbf{0}$~\cite{olver2010nist}.

The Type-II MLD considered here is a special case of the
multivariate generalized Gaussian distribution (MGGD), obtained by
setting the shape parameter $\beta=0.5$~\cite{gomez1998multivariate}.
Its pdf is
\begin{equation}
\begin{aligned}
p_{\mathrm{II}}(\mathbf{y} \mid \boldsymbol{\Sigma})
&=
\frac{\Gamma(K/2)}
{2^{K+1}\pi^{K/2}
|\boldsymbol{\Sigma}|^{1/2}\Gamma(K)}
\\
&\quad\times
\exp\left(
-\frac{1}{2}
\sqrt{
\mathbf{y}^{\top}
\boldsymbol{\Sigma}^{-1}
\mathbf{y}
}
\right).
\end{aligned}
\label{eq:typeII_mld}
\end{equation}
Here, $\boldsymbol{\Sigma}$ is a dispersion matrix rather than the
covariance matrix; under this parameterization, $\mathbb{E}[\mathbf{y}\mathbf{y}^{\top}]
=4(K+1)\boldsymbol{\Sigma}$.

For $K=1$, both \eqref{eq:typeI_mld} and \eqref{eq:typeII_mld}
reduce to the univariate Laplace distribution~\cite{kotz2001laplace}.
Despite sharing this univariate special case, the two constructions
are fundamentally different for $K>1$. In particular, the Type-I
density involves a dimension-dependent modified Bessel function,
whereas the Type-II density has a simpler exponential dependence on
the Mahalanobis radius. These differences are also reflected in their
stochastic representations, which provide a convenient way to
understand their distinct marginal behavior as $K$ increases.

\medskip
\noindent\textbf{Stochastic Representation of Type-I MLD:}
A Type-I MLD random vector $\mathbf{y}_K\in\mathbb{R}^{K}$ can be
generated through the Gaussian scale-mixture representation
\cite{Eltoft2006MLD}
\begin{equation}
    \mathbf{y}_K
    =
    \sqrt{w}\,\mathbf{A}_K\mathbf{z}_K,
    \;
    w\sim\operatorname{Exp}(1),
    \;
    \mathbf{z}_K\sim
    \mathcal{N}(\mathbf{0},\mathbf{I}_K),
    \label{eq:typeI_rep}
\end{equation}
where $w$ and $\mathbf{z}_K$ are independent and $\mathbf{A}_K\mathbf{A}_K^{\top}
    =
    \boldsymbol{\Sigma}_K$.
Thus, conditional on $w$, $
    \mathbf{y}_K\mid w
    \sim
    \mathcal{N}
    \left(
    \mathbf{0},
    w\boldsymbol{\Sigma}_K
    \right)$.
    
Importantly, the mixing variable $w$ does not depend on the dimension
$K$, which is consistent with the preservation of Laplacian marginals
as $K$ increases.

\medskip
\noindent\textbf{Stochastic Representation of Type-II MLD:}
A Type-II MLD random vector $\mathbf{y}_K\in\mathbb{R}^{K}$ admits the
radial--directional representation~\cite{pascal2013parameter}:
\begin{equation}
    \mathbf{y}_K
    =
    r_K\mathbf{A}_K\mathbf{u}_K,
    \;
    r_K\sim\operatorname{Gamma}(K,2),
    \;
    \mathbf{A}_K\mathbf{A}_K^{\top}
    =
    \boldsymbol{\Sigma}_K,
    \label{eq:typeII_rep}
\end{equation}
where $r_K$ and $\mathbf{u}_K$ are independent and $\mathbf{u}_K
    \sim
    \operatorname{Unif}(\mathbb{S}^{K-1})$.
Under the shape--scale parameterization of the Gamma distribution, $\mathbb{E}[r_K]=2K$, $\mathbb{E}[r_K^2]=4K(K+1)$. The random direction can equivalently be generated as $ \mathbf{u}_K
    =\mathbf{g}_K/
    \|\mathbf{g}_K\|_2$, $\mathbf{g}_K
    \sim
    \mathcal{N}(\mathbf{0},\mathbf{I}_K)$. Unlike the Type-I representation, both the radial distribution and
the geometry of the random direction depend on $K$. This
dimension-dependent structure is central to the high-dimensional
marginal behavior of the Type-II MLD, as shown next.

\subsection{Marginal Behavior as $K$ Increases}

The stochastic representations above reveal different marginal
behaviors for the two MLD constructions. For the Type-I MLD, let
$\mathbf{a}_{i,K}^{\top}$ denote the $i$th row of $\mathbf{A}_K$.
Then the $i$th component of $\mathbf{y}_K$ is $y_{i,K}
    =
    \sqrt{w}\,
    \mathbf{a}_{i,K}^{\top}\mathbf{z}_K$. Since $\mathbf{a}_{i,K}^{\top}\mathbf{z}_K
    \sim
    \mathcal{N}(0,\Sigma_{K,ii})$, and $w\sim\operatorname{Exp}(1)$ is independent of
$\mathbf{z}_K$, where $\Sigma_{K,ii}$ is the $i$th diagonal element of $\boldsymbol{\Sigma}_K$, the Gaussian scale mixture yields a univariate
Laplace distribution for every $K$. Hence, the Type-I construction
preserves its Laplacian marginals as the dimension increases.

The Type-II MLD behaves differently. From
\eqref{eq:typeII_rep}, its $i$th component is $y_{i,K}
    = r_K\mathbf{a}_{i,K}^{\top}\mathbf{u}_K$. Using 
    $\mathbb{E}
    [\mathbf{u}_K\mathbf{u}_K^{\top}]
    =\mathbf{I}_K/K$
and
$\mathbb{E}[r_K^2]=4K(K+1)$, we obtain $\operatorname{Var}(y_{i,K})
    =
    4(K+1)\Sigma_{K,ii}$. Therefore, the standardized marginal can be decomposed as
    \vspace{-0.2cm}
\begin{equation}
\frac{y_{i,K}}
{\sqrt{\operatorname{Var}(y_{i,K})}}
=
\frac{r_K}
{\sqrt{\mathbb{E}[r_K^2]}}
\frac{
\sqrt{K}\,
\mathbf{a}_{i,K}^{\top}\mathbf{u}_K
}
{\sqrt{\Sigma_{K,ii}}}.
\label{eq:typeII_standardized}
\end{equation}

\vskip 2ex
\noindent\textbf{Proposition 1:}
For any fixed coordinate $i$, as $K\rightarrow\infty$, the
standardized marginal of the Type-II MLD converges in distribution
to a standard Gaussian:
\begin{equation}
    \frac{y_{i,K}}
    {\sqrt{\operatorname{Var}(y_{i,K})}}
    \xrightarrow{d}
    \mathcal{N}(0,1).
    \label{eq:typeII_limit}
\end{equation}

\noindent\textit{Proof:}
For the radial term,
\vspace{-0.2cm}
\begin{equation}
\frac{r_K}
{\sqrt{\mathbb{E}[r_K^2]}}
=
\frac{r_K}{2K}
\sqrt{\frac{K}{K+1}}
\xrightarrow{p}1,
\label{eq:radial_limit}
\end{equation}
since
$r_K/(2K)\xrightarrow{p}1$ for
$r_K\sim\operatorname{Gamma}(K,2)$.

For the directional term, using $
    \mathbf{u}_K
    =\mathbf{g}_K/\|\mathbf{g}_K\|_2$,
define $\mathbf{b}_{i,K}
    =\mathbf{a}_{i,K}/\sqrt{\Sigma_{K,ii}}$. Since
$\|\mathbf{b}_{i,K}\|_2=1$, we have $\frac{
\sqrt{K}\,
\mathbf{a}_{i,K}^{\top}\mathbf{u}_K
}
{\sqrt{\Sigma_{K,ii}}}
=
\frac{
\mathbf{b}_{i,K}^{\top}\mathbf{g}_K
}
{
\|\mathbf{g}_K\|_2/\sqrt{K}
}$. For every $K$, $
    \mathbf{b}_{i,K}^{\top}\mathbf{g}_K
    \sim
    \mathcal{N}(0,1)$, while $\|\mathbf{g}_K\|_2/\sqrt{K}
    \xrightarrow{p}1$. Thus, by Slutsky's theorem~\cite{vanderVaart1998asymptotic},
\begin{equation}
\frac{
\sqrt{K}\,
\mathbf{a}_{i,K}^{\top}\mathbf{u}_K
}
{\sqrt{\Sigma_{K,ii}}}
\xrightarrow{d}
\mathcal{N}(0,1).
\label{eq:directional_limit}
\end{equation}
Combining \eqref{eq:radial_limit} and
\eqref{eq:directional_limit} in
\eqref{eq:typeII_standardized} and applying Slutsky's theorem again
proves \eqref{eq:typeII_limit}.

Thus, while the Type-I MLD retains Laplacian marginals for all $K$,
the standardized Type-II marginals become asymptotically Gaussian.
As $K$ increases, the normalized radial component concentrates around
one, while the properly scaled directional component approaches a
Gaussian distribution. Consequently, the Type-II marginals become
increasingly Gaussian-like in high dimensions.
\vspace{-0.1cm}

\section{Numerical Results and Signal Processing Illustration}
\vspace{-0.2cm}
\subsection{Validation of Marginal Behavior}

We validate the marginal behavior using \(2\times10^5\) samples for \(K\in\{2,5,100\}\), with \(\boldsymbol{\Sigma}_K=\mathbf I_K\). Standardized first-coordinate densities are compared with unit-variance Gaussian and Laplace references.

\begin{figure}[t]
    \centering
    
    \includegraphics[width=\columnwidth]{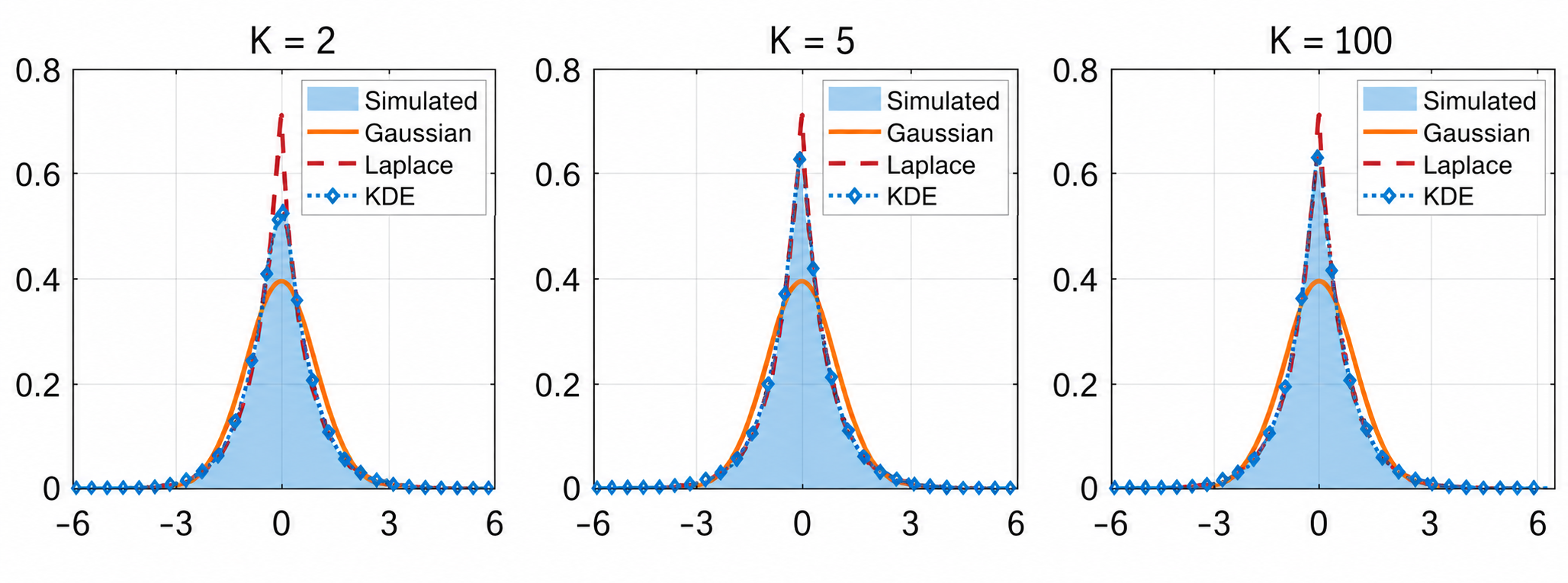}
    
    \vspace{-0.1cm}
    
    (a) Type-I MLD
        
    \includegraphics[width=\columnwidth]{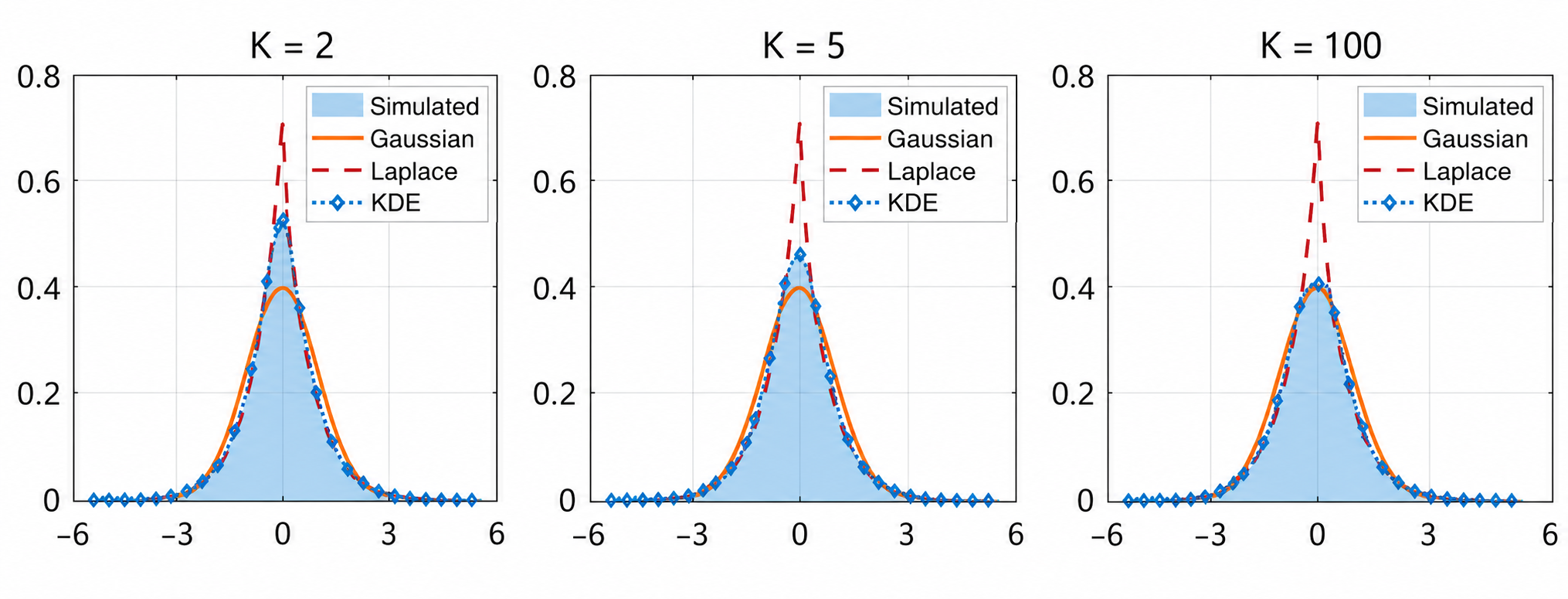}
    
    \vspace{-0.1cm}
    
    (b) Type-II MLD

   \caption{Empirical first-coordinate marginal densities of $y_{1,K}$ for
$K\in\{2,5,100\}$, compared with the corresponding Gaussian
and Laplace densities. (a) Type-I MLD, whose marginals remain
Laplacian as $K$ increases. (b) Type-II MLD, whose standardized
marginals become increasingly Gaussian-like as $K$ increases,
with theoretical kurtosis $3+6/(K+1)$ approaching the Gaussian
value $3$ at rate $O(K^{-1})$.}
    \label{fig:marginal_density}
\end{figure}
Fig.~\ref{fig:marginal_density} shows that the Type-I marginals remain
close to the Laplace reference across all $K$, whereas the Type-II
marginals progressively approach the Gaussian reference as $K$
increases, supporting the asymptotic result in Proposition~1.

To quantify this behavior, we evaluate marginal kurtosis and the
integrated squared error (ISE)~\cite{jones1991ise},
\begin{equation}
\mathrm{ISE}
=
\int
\left[\hat{p}(x)-p_{\mathrm{ref}}(x)\right]^2 dx,
\label{eq:ise}
\end{equation}
where $p_{\mathrm{ref}}(x)$ denotes either the unit-variance Gaussian
or Laplace reference density.
\begin{table}[t]
\centering
\caption{Marginal behavior of Type-I and Type-II MLDs as $K$ increases.}
\label{tab:marginal_behavior}
\resizebox{\columnwidth}{!}{%
\begin{tabular}{c|ccc|ccc}
\toprule
& \multicolumn{3}{c|}{Type-I MLD}
& \multicolumn{3}{c}{Type-II MLD} \\
$K$
& Kurt. & ISE-G & ISE-L
& Kurt. & ISE-G & ISE-L \\
\midrule
2
& 5.9074 & $2.8862{\times}10^{-2}$ & $1.0232{\times}10^{-4}$
& 4.9095 & $1.2433{\times}10^{-2}$ & $1.6424{\times}10^{-1}$ \\

5
& 6.0888 & $2.9348{\times}10^{-2}$ & $1.2428{\times}10^{-4}$
& 4.0153 & $3.0395{\times}10^{-3}$ & $1.5912{\times}10^{-1}$ \\

100
& 6.0123 & $3.5102{\times}10^{-2}$ & $1.5231{\times}10^{-4}$
& 3.0489 & $1.3503{\times}10^{-5}$ & $6.9513{\times}10^{-2}$ \\
\bottomrule
\end{tabular}%
}
\end{table}
The Gaussian and Laplace distributions have kurtosis values of $3$ and $6$,
respectively \cite{decarlo1997kurtosis}. As shown in Table~\ref{tab:marginal_behavior}, the
Type-I marginal maintains a kurtosis near $6$ and a small
$\mathrm{ISE}_{\mathrm{L}}$ across all $K$. In contrast, the Type-II
kurtosis approaches $3$, while $\mathrm{ISE}_{\mathrm{G}}$ decreases
rapidly with increasing $K$. These results support Proposition~1 and
confirm the increasingly Gaussian marginal behavior of the Type-II
MLD in high dimensions.
\vspace{-0.2cm}
\subsection{IVA-L-SOS Illustration}
\vspace{-0.2cm}
\subsubsection{IVA-L-SOS and Source Identification}
We next use IVA-L-SOS to illustrate the practical implications of the distinct high-dimensional behaviors of the Type-I and Type-II MLDs. IVA addresses the JBSS problem, where $K$ observed datasets are modeled as $\mathbf{x}^{[k]}
    =
    \mathbf{A}^{[k]}\mathbf{s}^{[k]}$, $k=1,\ldots,K$,
with unknown mixing matrices $\mathbf{A}^{[k]}$. IVA estimates
demixing matrices $\mathbf{W}^{[k]}$ such that
$\mathbf{y}^{[k]}=\mathbf{W}^{[k]}\mathbf{x}^{[k]}$.

To characterize the statistical dependence across datasets, the source
components corresponding to the same source index are grouped into source
component vectors (SCVs). The $n$th SCV is defined as:
$\mathbf{s}_n =
\left[
s_n^{[1]},\ldots,s_n^{[K]}
\right]^\top
\in \mathbb{R}^{K}$, $n=1,\ldots,N$, with corresponding estimated SCV $\mathbf{y}_n =
\left[
y_n^{[1]},\ldots,y_n^{[K]}
\right]^\top
\in \mathbb{R}^{K}$.

IVA seeks to maximize independence among distinct SCVs while
exploiting the statistical dependence within each SCV \cite{anderson2014independent}. The IVA maximum-likelihood
objective is:
\begin{equation}
\mathcal{L}_{\mathrm{IVA}}(\boldsymbol{\mathcal{W}})
=
\sum_{n=1}^{N}\log p_n(\mathbf{y}_n)
+
\sum_{k=1}^{K}
\log\left|\det\mathbf{W}^{[k]}\right|,
\label{eq:iva_ml}
\end{equation}
where $p_n(\mathbf{y}_n)$ denotes the joint density of the $n$th SCV and
$\boldsymbol{\mathcal{W}}=\{\mathbf{W}^{[k]}\}_{k=1}^{K}$. Maximizing
\eqref{eq:iva_ml} promotes independence among distinct SCVs while
exploiting the statistical dependence within each SCV.

The identification condition of IVA-L-SOS depends on both the
second-order statistics (SOS) and higher-order statistics (HOS) of
the SCVs. In particular, consider a subset
$\boldsymbol{\alpha}\subseteq\{1,\ldots,K\}$ of source components
within two SCVs, denoted by $\mathbf{s}_{n,\boldsymbol{\alpha}}$ and
$\mathbf{s}_{m,\boldsymbol{\alpha}}$. If these subsets are Gaussian,
they cannot be identified if and only if there exists a full-rank
diagonal matrix $\mathbf{D}$ such that $\mathbf{R}_{m,\boldsymbol{\alpha}} =
    \mathbf{D}
    \mathbf{R}_{n,\boldsymbol{\alpha}}
    \mathbf{D}$, where
$\mathbf{R}_{n,\boldsymbol{\alpha}}
=\mathbb{E}\{
\mathbf{s}_{n,\boldsymbol{\alpha}}
\mathbf{s}_{n,\boldsymbol{\alpha}}^{\top}\}$
denotes the correlation matrix of the corresponding source subset
\cite{anderson2014independent,adali2014diversity,long2020iva}. Thus, nonproportional SOS
structures across SCVs can provide sufficient diversity for
separation even for Gaussian sources, whereas source non-Gaussianity
provides additional HOS information for identification.

We next use IVA-L-SOS to demonstrate the practical impact of the
distinct high-dimensional behaviors of the Type-I and Type-II MLDs.
\vspace{-0.2cm}
\begin{figure*}[t]
    \centering
    \begin{minipage}[t]{0.40\textwidth}
        \centering
        \includegraphics[width=\linewidth]{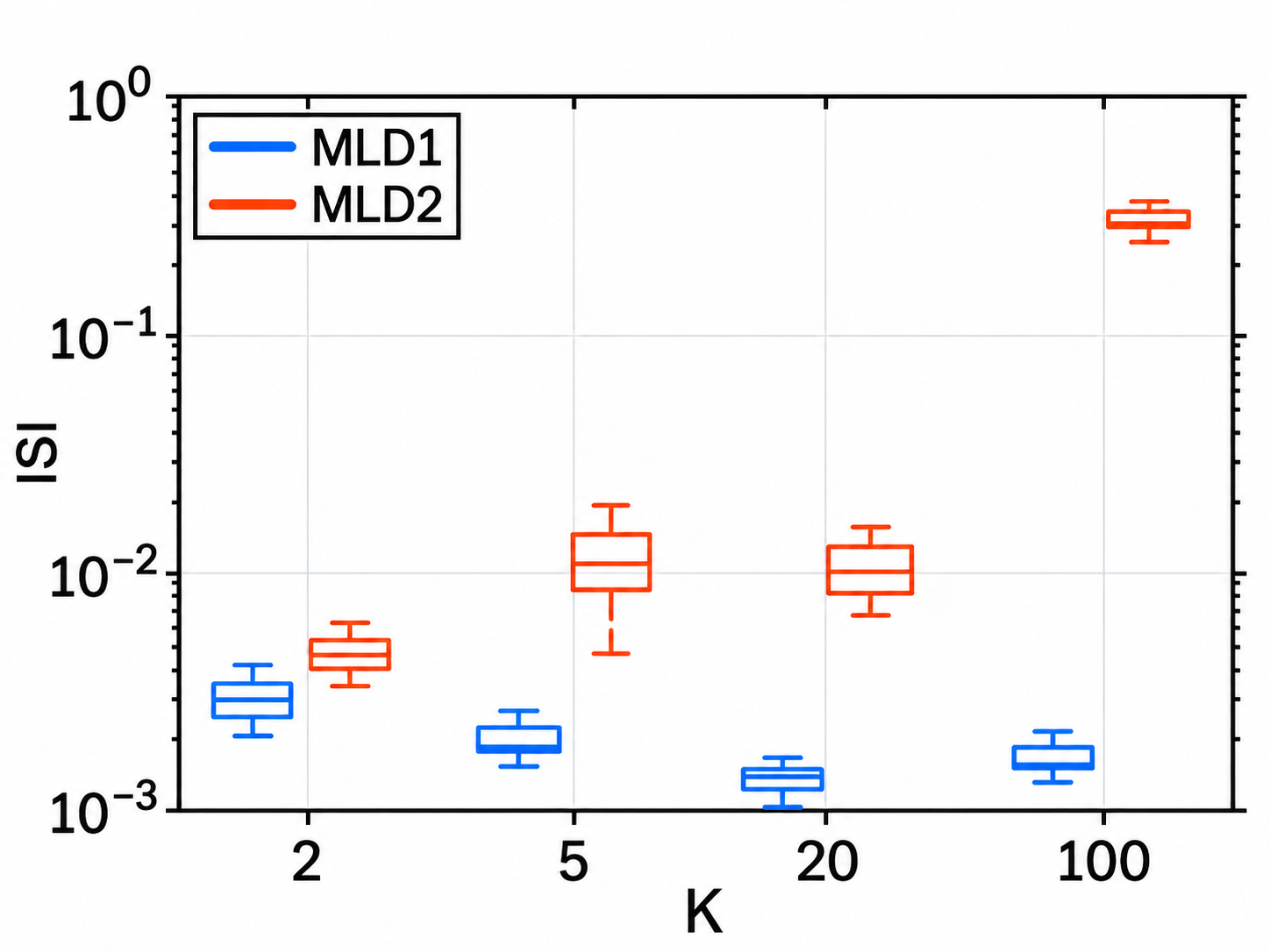}
        \vspace{-0.12cm}
        \centerline{(a)  IVA-L-SOS for Type I and II MLD}
    \end{minipage}
    \hspace{0.04\textwidth}
    \begin{minipage}[t]{0.40\textwidth}
        \centering
        \includegraphics[width=\linewidth]{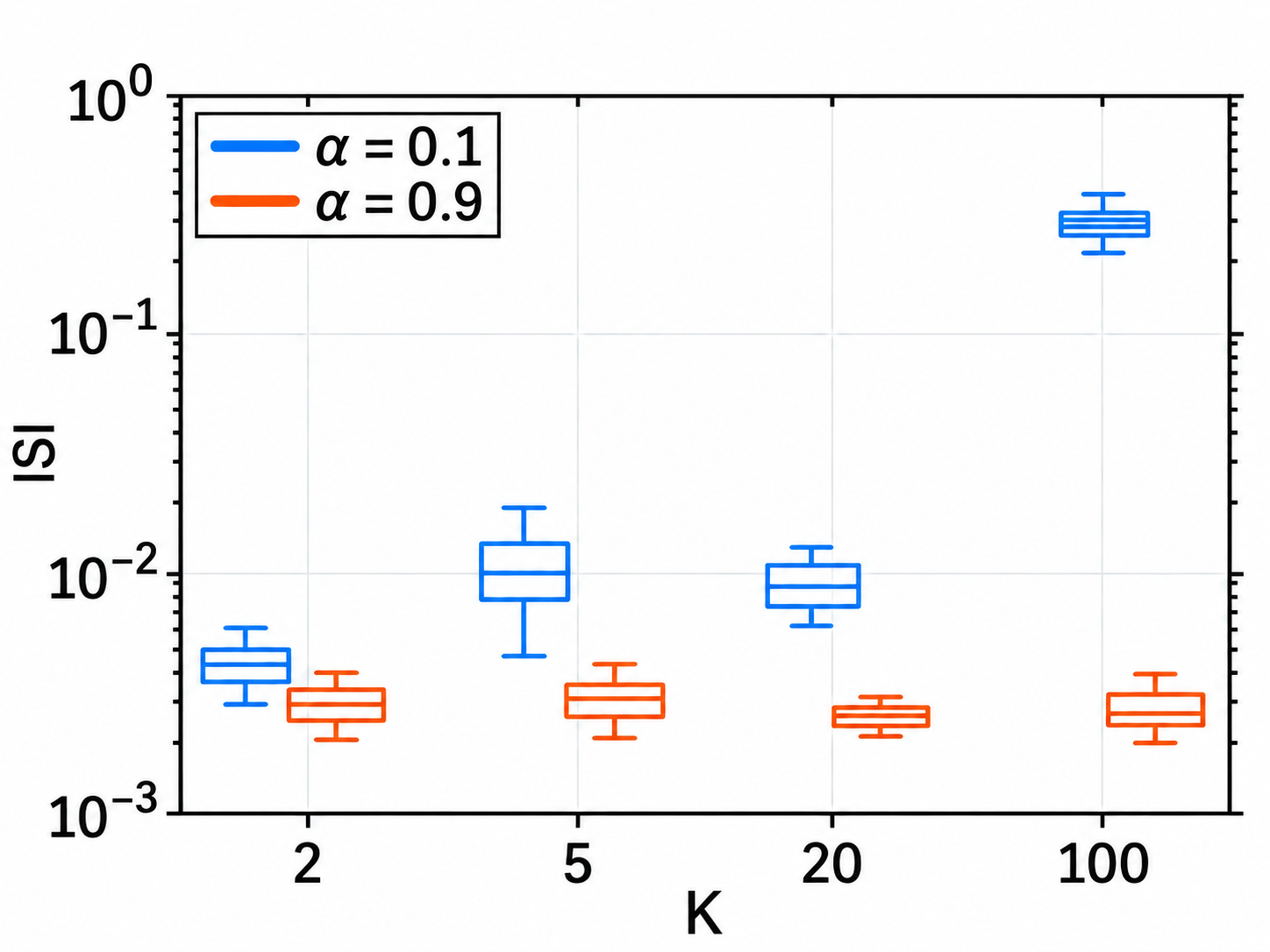}
        \vspace{-0.12cm}
        \centerline{(b)  IVA-L-SOS for type II MLD}
    \end{minipage}

    \vspace{-0.08cm}
   \caption{IVA-L-SOS separation performance as \(K\) increases using \(V=100000\) samples and 15 independent trials:
(a) Type-I versus Type-II MLDs with \(\alpha=0.1\);
(b) Type-II MLD with \(\alpha=0.1\) and \(\alpha=0.9\), examining whether stronger dependence can mitigate the loss of marginal non-Gaussianity as \(K\) increases. Type-I is omitted from (b) since its marginals remain Laplacian for all \(K\). Lower ISI indicates better separation.}
    \label{fig:iva_results}
    \vspace{-0.15cm}
\end{figure*}
\subsubsection{Source Separation Experiments}
We generate SCVs from Type-I and Type-II MLDs for
$K\in\{2,5,20,100\}$, with the $n$th SCV characterized by

\begin{equation}
    \boldsymbol{\Sigma}_n
    =
    (1-\alpha)\mathbf{I}_K
    +\alpha\mathbf{Q}_n\mathbf{Q}_n^{\top},
    \label{eq:sim_cov}
\end{equation}
where $\mathbf{Q}_n\in \mathbb{R}^{K\times K}$ is randomly generated with normalized rows.
The parameter $\alpha\in[0,1]$ controls the SOS diversity across SCVs,
which is relevant to the IVA identification condition. For large
$\alpha$, the source-specific term
$\mathbf{Q}_n\mathbf{Q}_n^{\top}$ yields more distinct covariance
structures across SCVs. As $\alpha$ approaches 0, the covariance
matrices become increasingly dominated by the common identity
component and hence more similar, reducing the SOS diversity
available for identification. We use $\alpha=0.9$ and $0.1$ to
represent high- and low-SOS-diversity settings, respectively.

\vskip 1ex
\noindent\textbf{Setting 1 -- Effect of MLD Construction:}
We fix $\alpha=0.1$, yielding SCV covariance structures with limited
SOS diversity, and compare Type-I and Type-II sources as $K$
increases. This setting examines the effect of weakening marginal non-Gaussianity on source identification when limited SOS information is available.

\vskip 1ex
\noindent\textbf{Setting 2 -- Role of SOS Diversity:}
We focus on Type-II sources and introduce greater diversity among the
SCV covariance structures. This setting examines whether increased
SOS diversity can support source identification as the HOS information
of Type-II sources decreases with increasing $K$.

All experiments are repeated over 15 independent trials \cite{adali2022reproducibilityspm,adali2022reproducibility,long2018consistent}. Source separation performance is evaluated using the average inter-symbol interference  \cite{anderson2014independent,adali2014diversity}, an extension of the ISI measure for blind source separation \cite{amari1996new}. The average isi measures the deviation of the overall mixing--demixing system from a permuted diagonal structure and is normalized to $[0,1]$, with $\mathrm{ISI}=0$ indicating perfect source separation up to scaling and permutation.

Fig.~2(a) shows that, under similar SOS structure (\(\alpha=0.1\)), IVA-L-SOS maintains low ISI for Type-I sources as \(K\) increases, whereas Type-II performance degrades at large \(K\), consistent with its weakening marginal non-Gaussianity. The stronger HOS information retained by Type-I, however, comes with a more complex score function and potentially greater numerical sensitivity than the simpler Type-II form. Fig.~2(b) further shows that increasing SOS diversity across SCVs improves Type-II separation at large \(K\), indicating that stronger SOS information can help compensate for the loss of marginal non-Gaussianity. Together, these results highlight the complementary roles of HOS and SOS in IVA-L-SOS.
\section{Summary and Discussion}

These findings highlight the importance of distinguishing between Type-I and Type-II MLDs in high-dimensional applications. The IVA-L-SOS experiments illustrate that the weakening marginal non-Gaussianity of the Type-II MLD can affect source separation performance considerably when the available SOS diversity is limited. This is important to observe both when assessing the performance of algorithms and their limitations, and also plays an important role when designing algorithms, as the selected multivariate model for the SCV plays a critical role in performance.

The result presented here for the marginals can be extended to show that the standardized MLD Type II distribution approaches a multivariate Gaussian distribution for the joint case as well, as the number of datasets increases, \(K\to\infty\), which have been omitted here due to space constraints. 
Another important next step is to connect the joint Gaussianization result directly to the identification conditions of IVA-L-SOS. In particular, as the Type-II source vector becomes increasingly Gaussian in the joint sense, the higher-order information exploited by Laplace-based scoring progressively vanishes, leaving source separation to rely primarily on second-order statistical diversity across datasets. This provides a natural theoretical framework for characterizing when IVA-L-SOS remains identifiable in high dimensions and when insufficient SOS diversity leads to performance degradation. Therefore, it is of interest to formalize this connection by incorporating the joint Gaussian limit into the identifiability analysis of IVA and quantifying the relative contributions of HOS and SOS information as a function of dimensionality. 
\vfill\pagebreak

\vfill\pagebreak
\section{ACKNOWLEDGMENTS}
This work was supported in part by grants NSF 2316420, NIH R01MH118695,
NIH R01MH123610, and NIH R01AG073949.

\bibliographystyle{IEEEbib}
\bibliography{strings,refs}

\end{document}